\documentclass[a4paper, 10pt, twocolumn]{article} 
\usepackage[british]{babel}
\usepackage{microtype}
\usepackage{amsmath,amsfonts,amsthm}
\usepackage[svgnames,table]{xcolor}
\definecolor{GammaDarkGreen}{rgb}{0.113,0.278,0.2745}
\definecolor{GammaCharcoal}{rgb}{0.0706, 0.0706, 0.0706}
\definecolor{GammaRed}{HTML}{B71325}
\definecolor{GammaGreen}{HTML}{004846}
\usepackage{booktabs}
\usepackage{lastpage}
\usepackage{graphicx}
\usepackage{enumitem}
\setlist{leftmargin=*,itemsep=0.4ex,parsep=0ex,topsep=0.8ex,partopsep=0ex}
\setlist[itemize]{label=\color{GammaRed}$\triangleright$}
\usepackage{sectsty}
\chapterfont{\normalfont\Large\color{GammaRed}}
\sectionfont{\normalfont\Large\color{GammaRed}}
\subsectionfont{\normalfont\large\color{GammaCharcoal}}
\subsubsectionfont{\normalfont\normalsize\color{GammaGreen}}

\usepackage{subfig}

\usepackage{caption}
\DeclareCaptionLabelFormat{abbrevfig}{\color{GammaRed}Fig.\ #2}
\DeclareCaptionLabelFormat{abbrevtab}{\color{GammaRed}Tab.\ #2}
\usepackage[pdftex]{hyperref}
\pdftrailerid{}
\hypersetup{colorlinks=true,linkcolor=GammaDarkGreen,citecolor=GammaDarkGreen,filecolor=GammaDarkGreen,urlcolor=GammaDarkGreen}

\addto\extrasenglish{%
}

\usepackage{geometry}
\usepackage[utf8]{inputenc}
\usepackage[T1]{fontenc}
\IfFileExists{nimbusmononarrow.sty}{\usepackage{nimbusmononarrow}}{}
\usepackage{tgheros}
\usepackage{sansmath}
\usepackage{fancyhdr}
\usepackage{titling}

\newcommand{\authorstyle}[1]{{\large\color{GammaCharcoal}#1}}
\newcommand{\institution}[1]{{\footnotesize\itshape\color{GammaDarkGreen}#1\/}}
\newcommand{\onbehalf}[1]{{\large\color{GammaCharcoal}#1}}

\pretitle{%
    \noindent
    \begin{minipage}[t]{0.63\textwidth}\vspace{20pt}
        \LARGE\color{GammaRed}
}

\posttitle{%
    \end{minipage}%
    \hfill
    \begin{minipage}[t]{0.33\textwidth}\vspace{-50pt}
        \raggedleft
        \includegraphics[width=\linewidth]{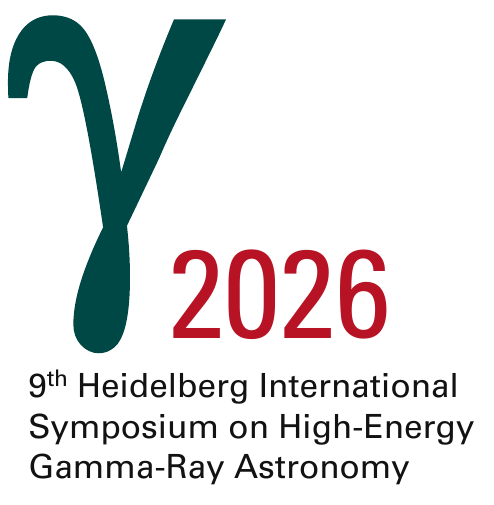}
    \end{minipage}%
}

\preauthor{\color{GammaDarkGreen}}
\postauthor{}
\predate{\begin{flushleft}\large\color{GammaRed}}
\postdate{\par\end{flushleft}}

\usepackage{lettrine}
\usepackage{xstring}
\newcommand{\initial}[1]{\lettrine[lines=2,findent=4pt,nindent=0pt]{\color{GammaRed}\emph{#1}}{}}
\newcommand{\lettrineabstract}[1]{\StrLeft{#1}{1}[\firstletter]\initial{\firstletter}\emph{{\StrGobbleLeft{#1}{1}}}}

\usepackage[backend=bibtex,style=numeric-comp,sorting=none,giveninits=true,citestyle=numeric]{biblatex}
\usepackage[autostyle=true]{csquotes}

\usepackage{lipsum}  
\usepackage{makecell} 

\title{
    A VHE all-sky survey with H.E.S.S.
}

\author{
	\authorstyle{P.~Goswami\textcolor{GammaDarkGreen}{\textsuperscript{1}*}, M.~Zacharias\textcolor{GammaDarkGreen}{\textsuperscript{1}}, S.~J.~Wagner\textcolor{GammaDarkGreen}{\textsuperscript{1}},   F.~A.~Benkhali\textcolor{GammaDarkGreen}{\textsuperscript{1\,$\dagger$}} 
	\newline \onbehalf{for the H.E.S.S. Collaboration}}
	\newline\newline
    {\footnotesize
        \textsuperscript{\color{GammaDarkGreen}1}\institution{Landessternwarte, Universität Heidelberg, Königstuhl 12, D-69117 Heidelberg, Germany}
    }
    \newline
    * Presenter 
    \newline
    {\footnotesize
        \textcolor{GammaDarkGreen}{$\dagger$}
        Now at: Deutsches Zentrum für Astrophysik (DZA), Postplatz 1, 02826 Görlitz, Germany
    }
}

\date{\today}
\newcommand{\website}{\href{https://plan.events.mpg.de/event/543/}{Proceedings of the 9th Heidelberg Gamma-Ray Symposium}} 

\begin{document}
\sansmath\maketitle
\thispagestyle{fancy}

\lettrineabstract{Imaging atmospheric Cherenkov telescopes have so far explored the 100 GeV–1 TeV band primarily through targeted observations and limited surveys, leaving the VHE extragalactic sky inhomogeneously sampled. In this work, we use 17 years of Fermi-LAT data to construct a homogeneous sample of candidates emitting above 100 GeV. From this sample, we select candidates that are neither associated with known TeV emitters nor have significant prior
H.E.S.S. exposure.
Among the candidates, we detect VHE emission with H.E.S.S. (High Energy Stereoscopic System) at a high success rate, demonstrating the high
efficiency of the Fermi-LAT–based preselection. For each detected source, we perform morphological and spectral analysis in the 0.1–100 TeV energy range using standard H.E.S.S. reconstruction and background-estimation procedures. The identified counterparts and measured spectral properties are consistent with AGN, in agreement with the blazar-dominated VHE extragalactic population. In this contribution, we present four previously unpublished VHE-emitting blazars and discuss the spectral and variability characteristics.
}

\section{Introduction}
Blazars dominate the extragalactic very-high-energy (VHE, $E>100$\,GeV) $\gamma$-ray sky, as shown by the current generation of imaging atmospheric Cherenkov telescopes (IACTs) such as H.E.S.S., MAGIC and VERITAS. The growing population of VHE blazars makes it possible to study particle acceleration to the highest energies in relativistic jets. However, most of these detections were obtained through targeted observations of promising candidates or during enhanced flux states. The narrow field of view, limited duty cycle and relatively long exposures required by IACTs make systematic large-area surveys difficult. Consequently, the extragalactic VHE sky, particularly in the 100\,GeV--1\,TeV range, has been observed with highly non-uniform exposure and temporal coverage. This observing strategy limits the construction of homogeneous source samples and preferentially selects bright, flaring objects ~\cite{HESS2025}.
 
The \emph{Fermi} Large Area Telescope (\emph{Fermi}-LAT), in contrast, provides repeated all-sky coverage through its wide field of view and continuous survey operations. Although only a few photons above 100\,GeV are detected per source, its long observational baseline and low background at these energies allow VHE candidates to be selected directly from individual detected photons, without relying on spectral extrapolations from lower energies. Previous studies have demonstrated the potential of long-term LAT observations for identifying new VHE-emitting blazars and for constructing systematically selected samples~\cite{Armstrong2015, Neronov2025}.
 
Following this approach, we selected a small sample of 4FGL sources \cite{Abdollahi2022,Ballet2023} as promising VHE candidates and observed them with the High Energy Stereoscopic System (H.E.S.S.). In this contribution, we report four new VHE sources detected with H.E.S.S. For each source we derive the best-fit VHE position and the corresponding H.E.S.S. source name, characterise the spectrum and the VHE variability.

\section{Data Analysis}

\subsection{H.E.S.S.}
H.E.S.S. is an array of five imaging atmospheric Cherenkov telescopes located in the Khomas Highland of Namibia, sensitive to $\gamma$ rays from a few tens of GeV to $\sim$100\,TeV. The results presented here are based on stereoscopic events recorded by the four 12-m telescopes (CT1--4).
The four sources were observed mainly in dedicated campaigns in 2023--2024. After run-quality selection and dead-time correction, the observation time listed in Table~\ref{tab:table1} were obtained.
 
The data were reconstructed with the Model Analysis~\cite{deNaurois2009}.
All results were cross-checked with an independent calibration and reconstruction chain~\cite{Parsons2014}, yielding consistent results. The high-level analysis was performed on the resulting photon lists with the open-source package \texttt{Gammapy} (v2.0.1) \cite{Donath2023}. Spectra and lightcurves were extracted from a circular ON region of $0.1^\circ$ radius centred on the best-fit position (Table~\ref{tab:table1}), with the background estimated using the reflected-region method~\cite{Berge2007}. 
The detection significances in Table~\ref{tab:table1} were derived from the cumulative ON/OFF counts following Li \& Ma~\cite{LiMa1983}. Source positions were obtained from a morphology fit of a point-like model, convolved with the PSF, to the counts maps above 100\,GeV.

\subsection{Fermi-LAT}
We analysed 17 years of \emph{Fermi}-LAT Pass~8 (P8R3) data~\cite{Atwood2013,Bruel2018}, spanning 2008 August 4 (MET 239557417) to 2025 August 2 (MET 773509417), in the energy range 100\,MeV--1\,TeV. 
\texttt{SOURCE}-class events (\texttt{P8R3\_SOURCE\_V3} IRFs) within a $15^\circ$ region of interest (ROI) were selected with a zenith-angle cut of $90^\circ$, and analysed with the Fermi Science Tools (v2.4.0) through the \texttt{enrico}~\cite{Sanchez2013} and \texttt{fermipy} 
packages. 
A binned maximum-likelihood fit with $0.1^\circ$ pixels was performed, in which the counts in each spatial and energy bin are compared with the prediction of a source model (4FGL-DR4 sources, Galactic diffuse emission \texttt{gll\_iem\_v07} and isotropic template) convolved with the IRFs.
 
 \subsection{Joint analysis}
\begin{figure}
    \includegraphics[scale=0.4]{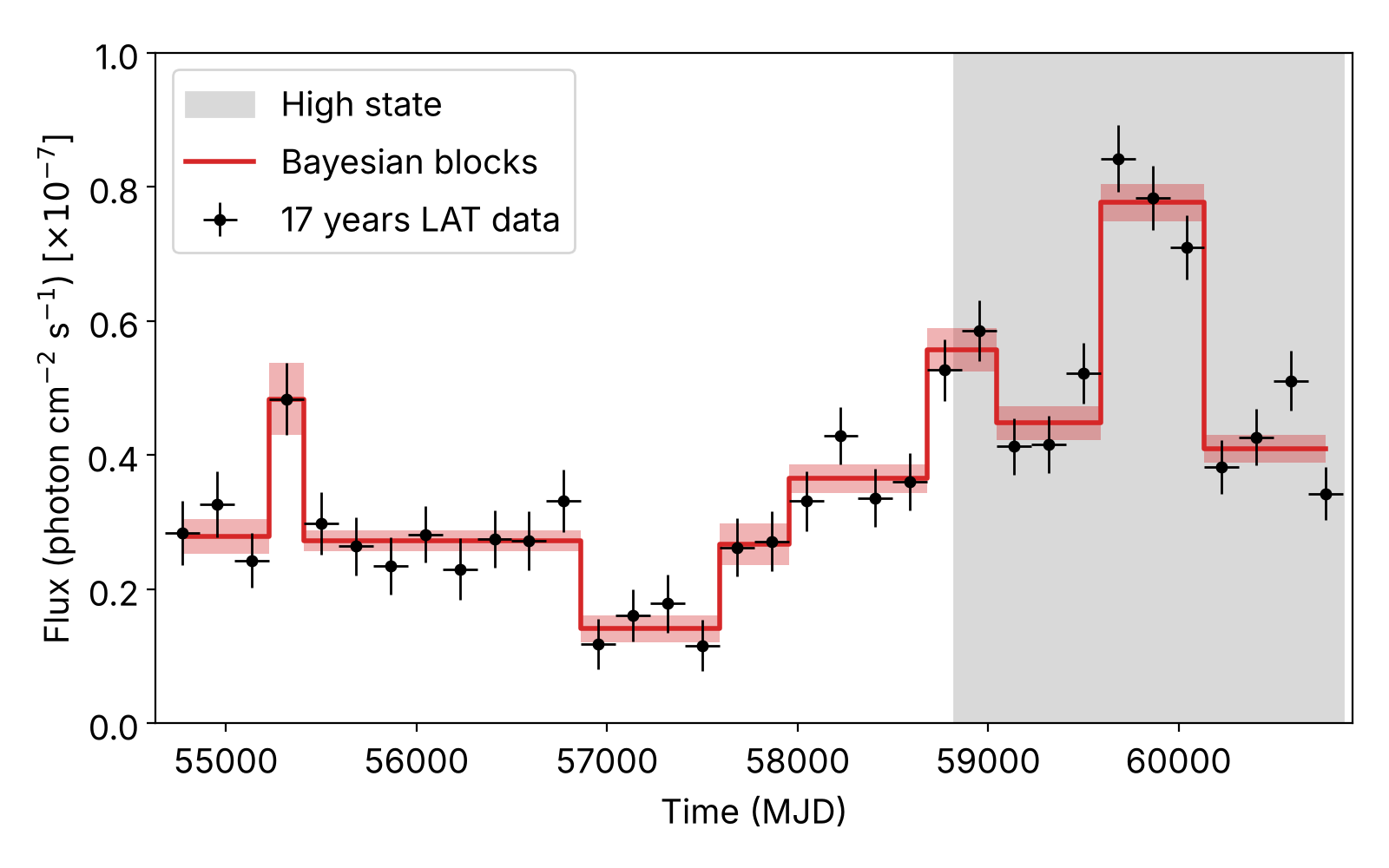}
    \caption{Fermi-LAT 17 years lightcurve (6m binning) for 4FGL\,J0543.9$-$5531. The selected spectral period is highlighted in grey.}
    \label{fig:fig1}
\end{figure}

For the joint H.E.S.S.--LAT analysis, the LAT counts cube, exposure, PSF and energy-dispersion files generated with \texttt{enrico} were imported into \texttt{Gammapy} as a \texttt{MapDataset} and fitted simultaneously with the H.E.S.S. ON/OFF spectral datasets. To avoid mixing flux states, we first derived the 17-year LAT light curve of each source and segmented it with the Bayesian Blocks algorithm. 
 Three sources show only mild GeV flux variations, and the LAT spectra were therefore integrated over the full 17-year period. For HESS\,J0543$-$555 (4FGL\,J0543.9$-$5531), the LAT lightcurve showed a prolonged high state (Fig.~\ref{fig:fig1}); we therefore restricted the LAT data to MJD 58823--60863, which partially overlaps with the H.E.S.S. observations.

\section{Results}
\subsection{New H.E.S.S. detections}
\begin{figure*}
    \centering
    \includegraphics[scale=0.4]{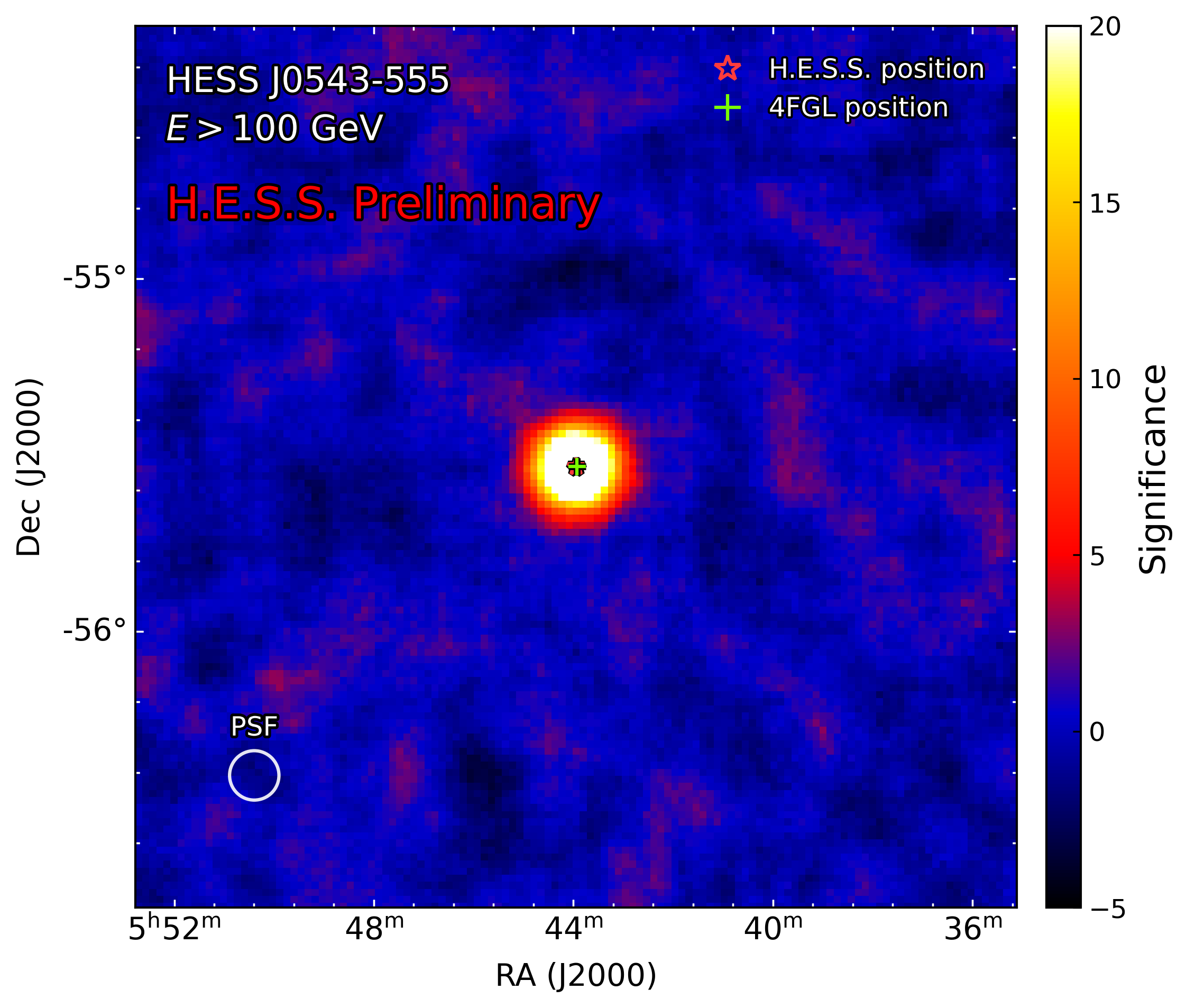}
    \includegraphics[scale=0.4]{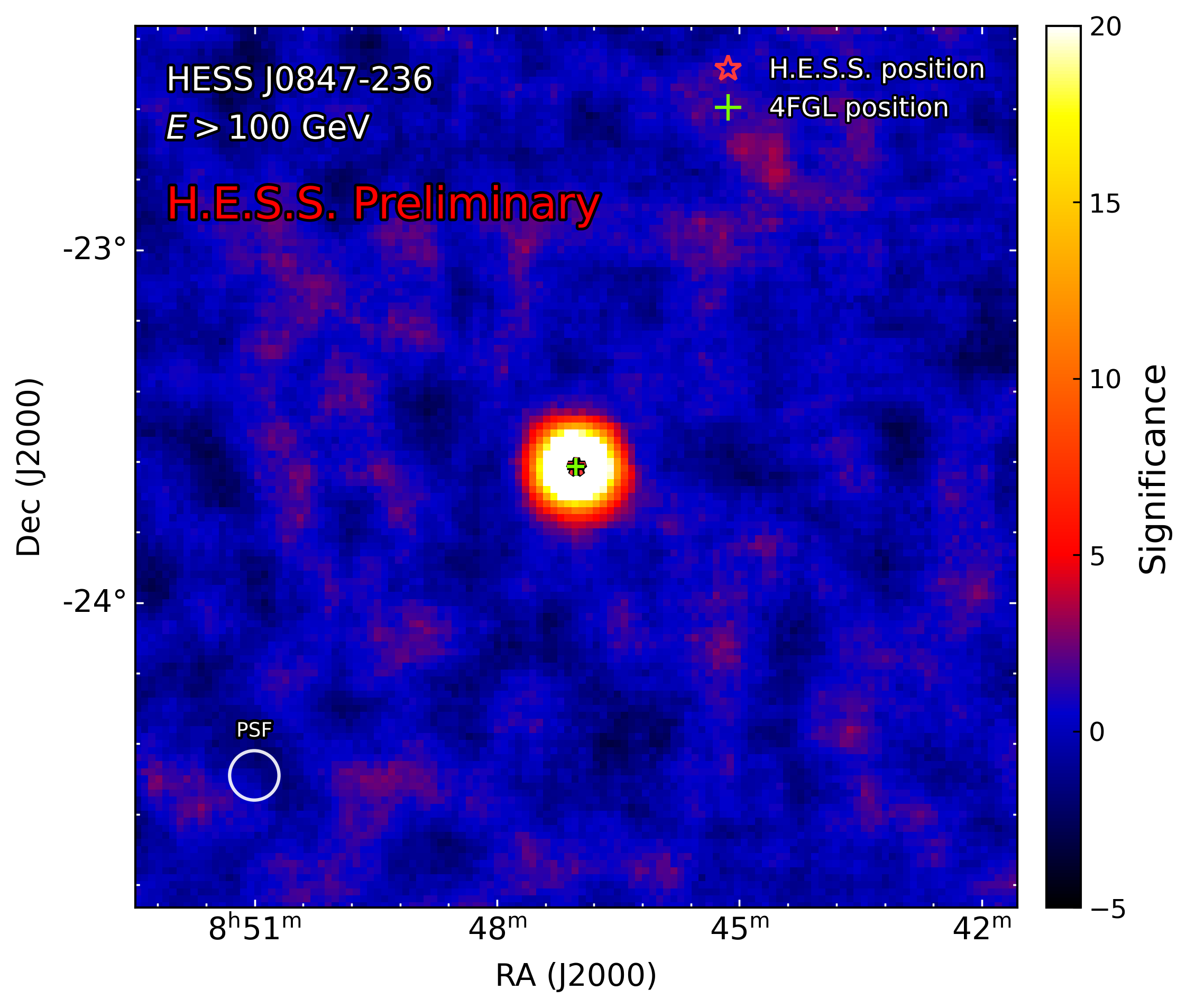}
    \includegraphics[scale=0.4]{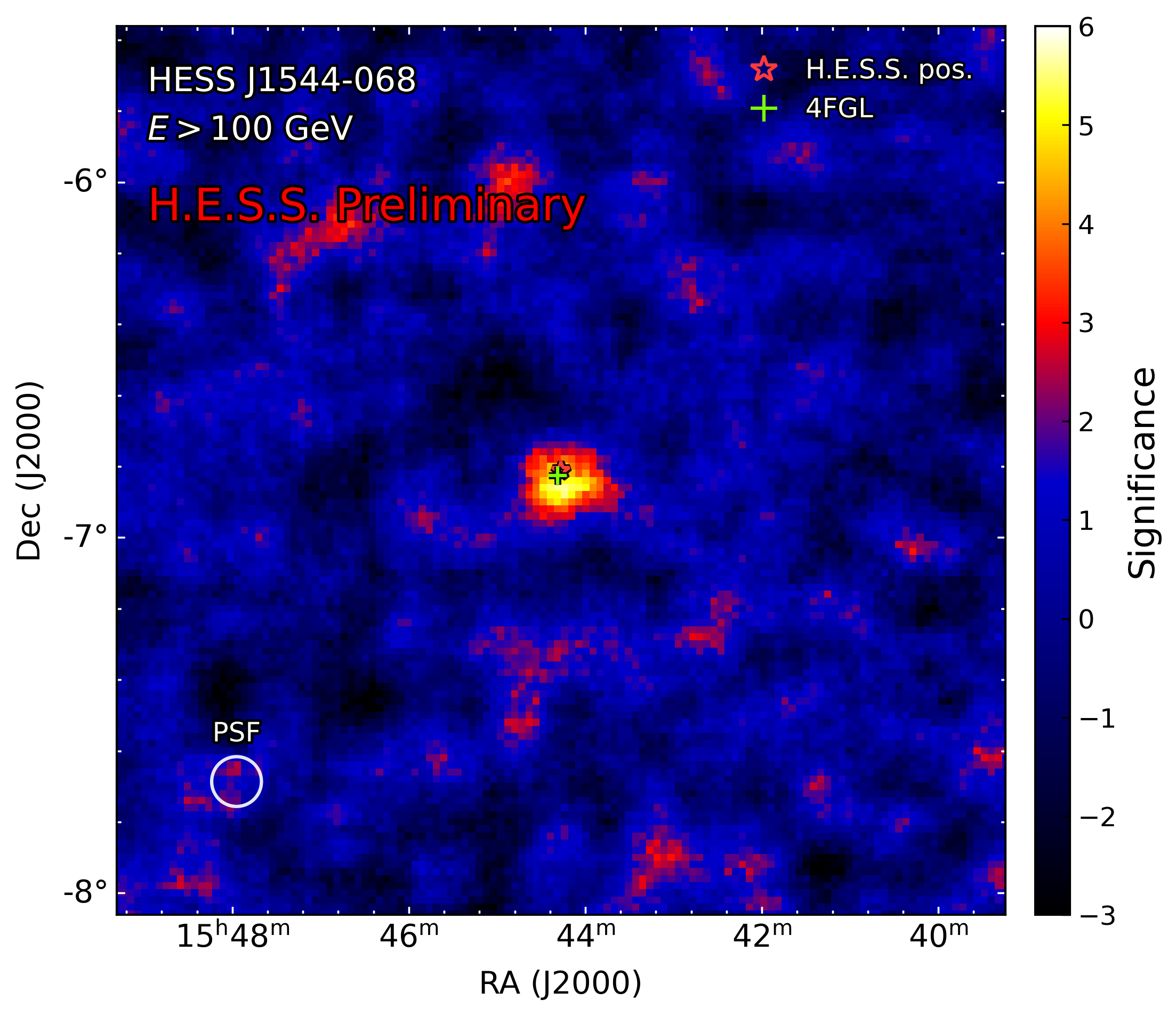}
    \includegraphics[scale=0.4]{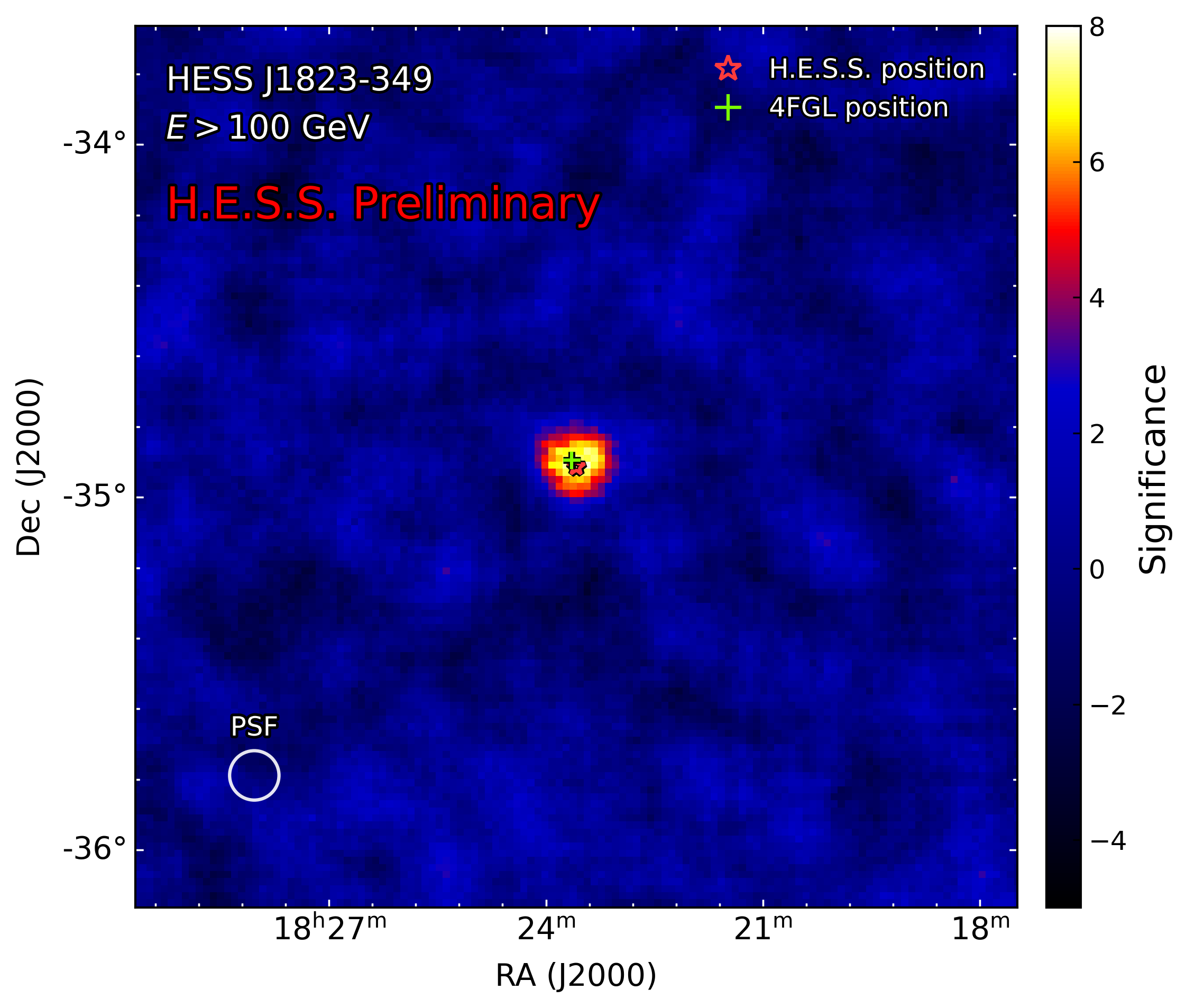}    
    \caption{H.E.S.S. significance maps above 100 GeV of the four sources. The best-fit H.E.S.S. position (in red) and the 4FGL counterpart (in green) agree closely. The white circle shows the 68\% containment radius of the PSF.}
    \label{fig:fig2}
\end{figure*}

All four candidates are detected with H.E.S.S. at significances above $5\sigma$ (Table~\ref{tab:table1}, Fig.~\ref{fig:fig2}). Two of the sources are bright VHE emitters: HESS\,J0543$-$555 is detected at $22.8\sigma$ in 38.6\,h and HESS\,J0847$-$236 at $33.1\sigma$ in 14.9\,h of observation time. 

The best-fit VHE positions, derived from the morphology fit above 100\,GeV, are listed in Table~\ref{tab:table1}. In all cases the emission is compatible with a point-like source, and the H.E.S.S. best-fit position coincides with the 4FGL counterpart within the positional uncertainties and within the 68\% containment radius of the H.E.S.S. PSF as shown in Fig.~\ref{fig:fig2}. The sources are associated with blazars detected at radio and/or X-ray energies with three are being bright X-ray sources (RBS\,0679, PMN\,J1823$-$3453 and, during its 2017--2018 outburst, 4FGL\,J1544.3$-$0649). 

\subsection{Spectral analysis}
\label{sec:spec}
\begin{figure*}
    \centering
    \includegraphics[scale=0.34]{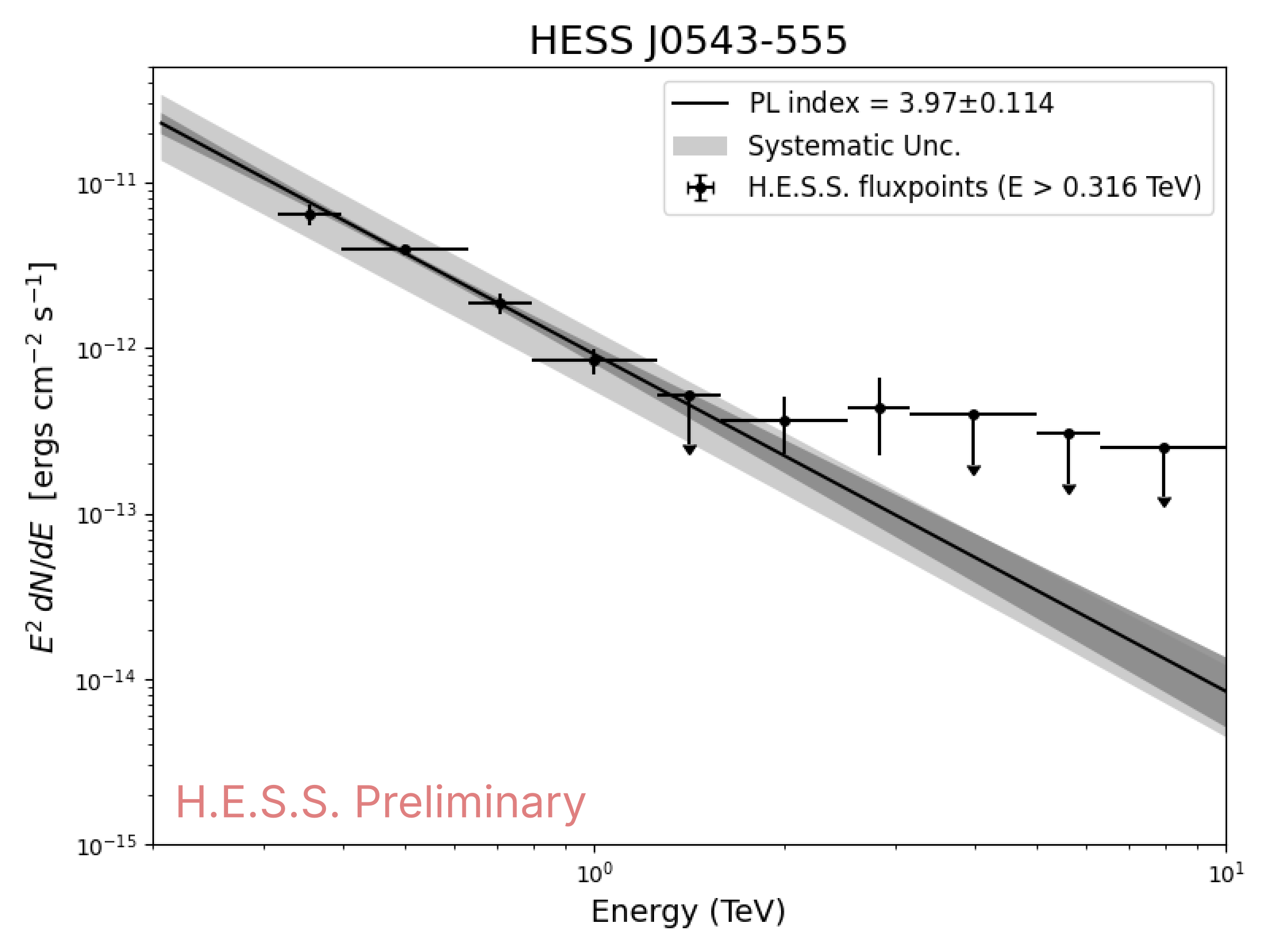}
    \includegraphics[scale=0.36]{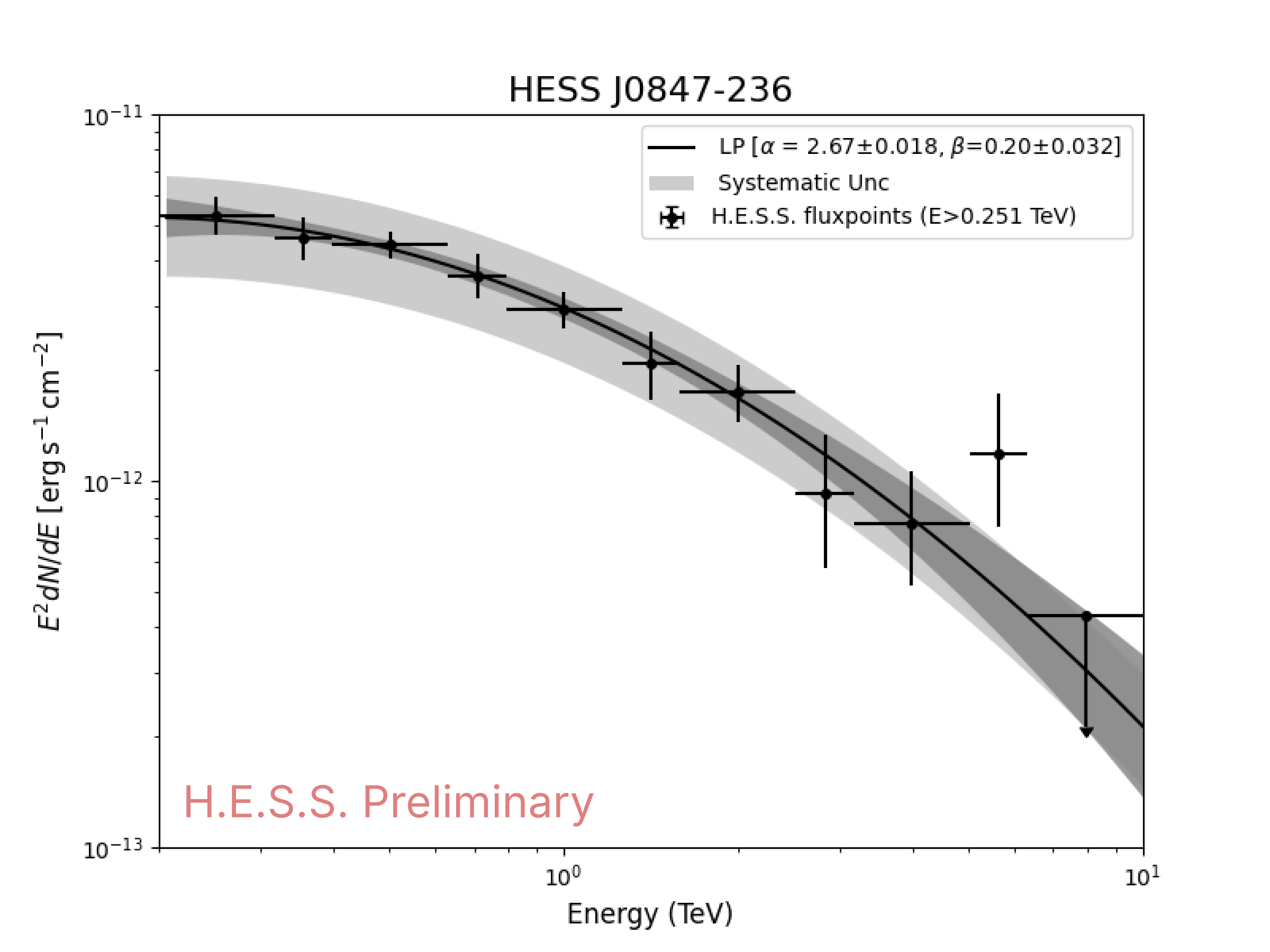}
    \includegraphics[scale=0.34]{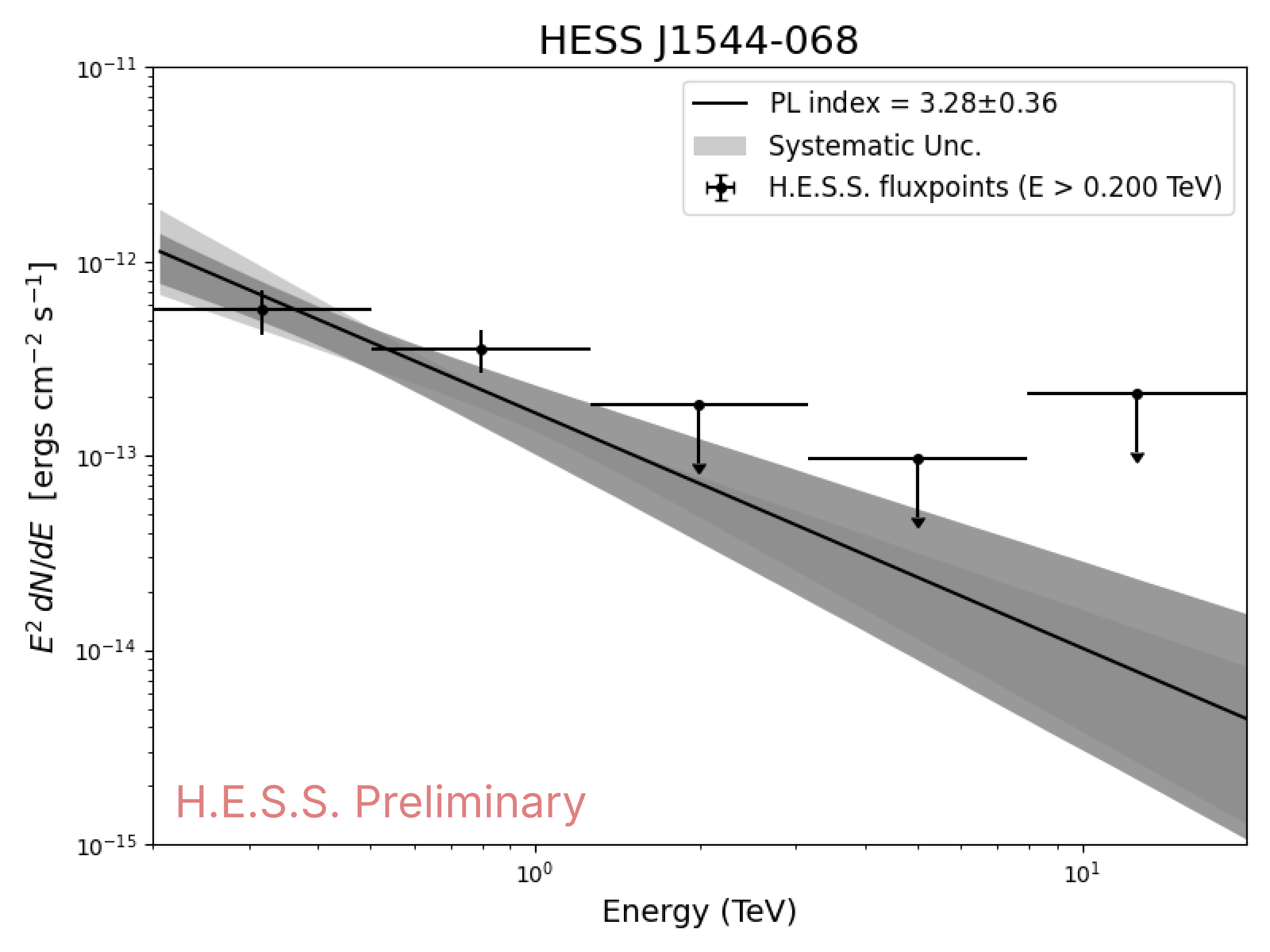}
    \includegraphics[scale=0.34]{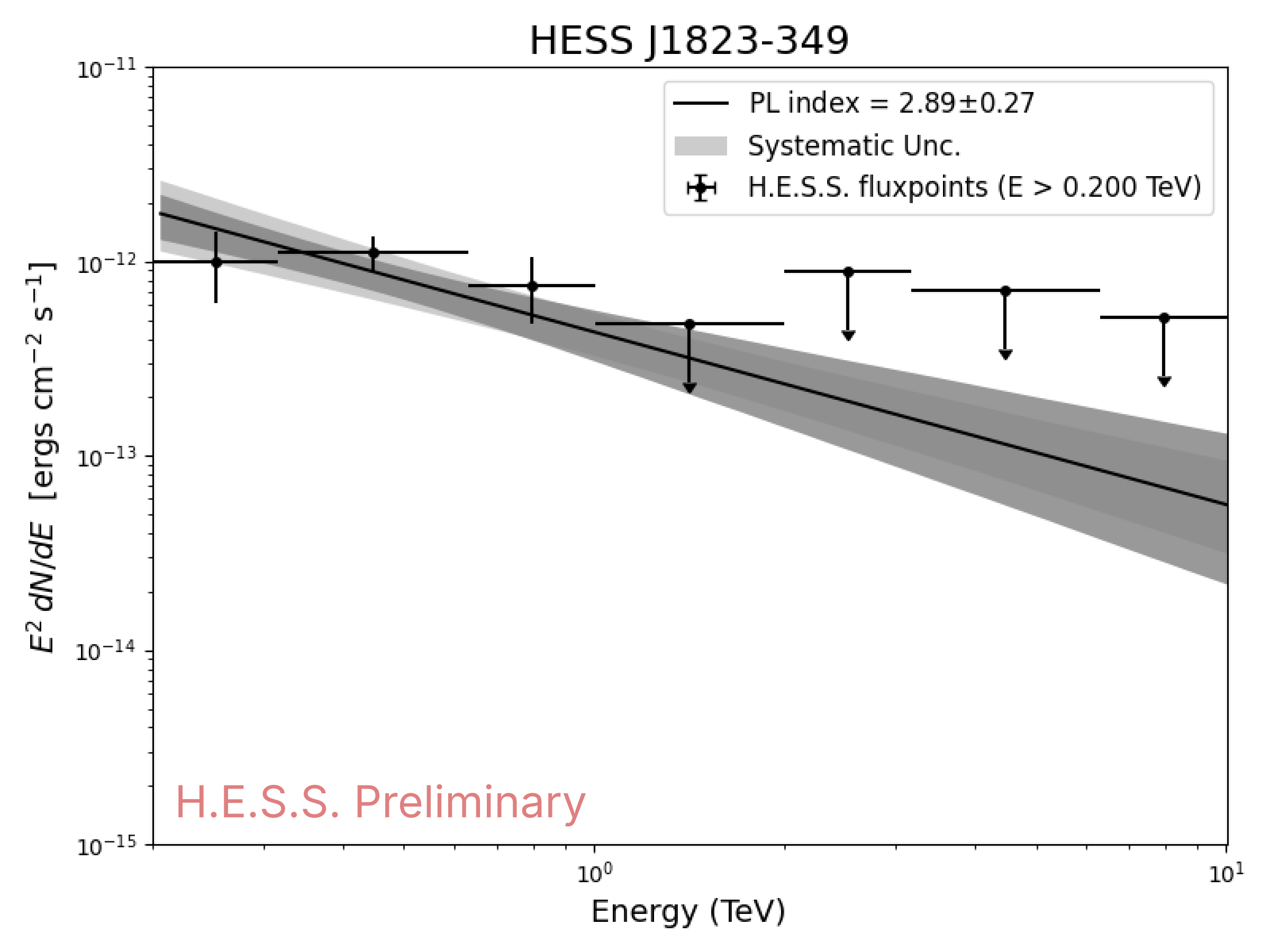}    
    \caption{H.E.S.S. spectra of the four sources above E=100 GeV}
    \label{fig:fig3}
\end{figure*}

 The H.E.S.S. spectra between 0.1 -- 100\,TeV were fitted with a power law (PL) and a log-parabola (LP, with the reference energy fixed at $E_0=1$\,TeV) models, and the preferred model was selected through a likelihood-ratio test between the nested hypotheses. The best-fit models and parameters are shown in Fig.~\ref{fig:fig3} and Table~\ref{tab:table2}. A PL adequately describes three sources, with steep observed indices ranging from $\Gamma$ $\sim$ 2.8 to 3.9. For HESS\,J0847$-$236, an LP with mild curvature ($\alpha=2.67$, $\beta=0.20$) is preferred over a PL ($\Delta$TS\,$=$\,12). The spectra are not corrected for absorption on the extragalactic background light (EBL); as expected, the softest spectrum is found for the most distant source, HESS\,J0543$-$555 at $z=0.273$.
 
\begin{figure*}
    \centering
    \includegraphics[scale=0.34]{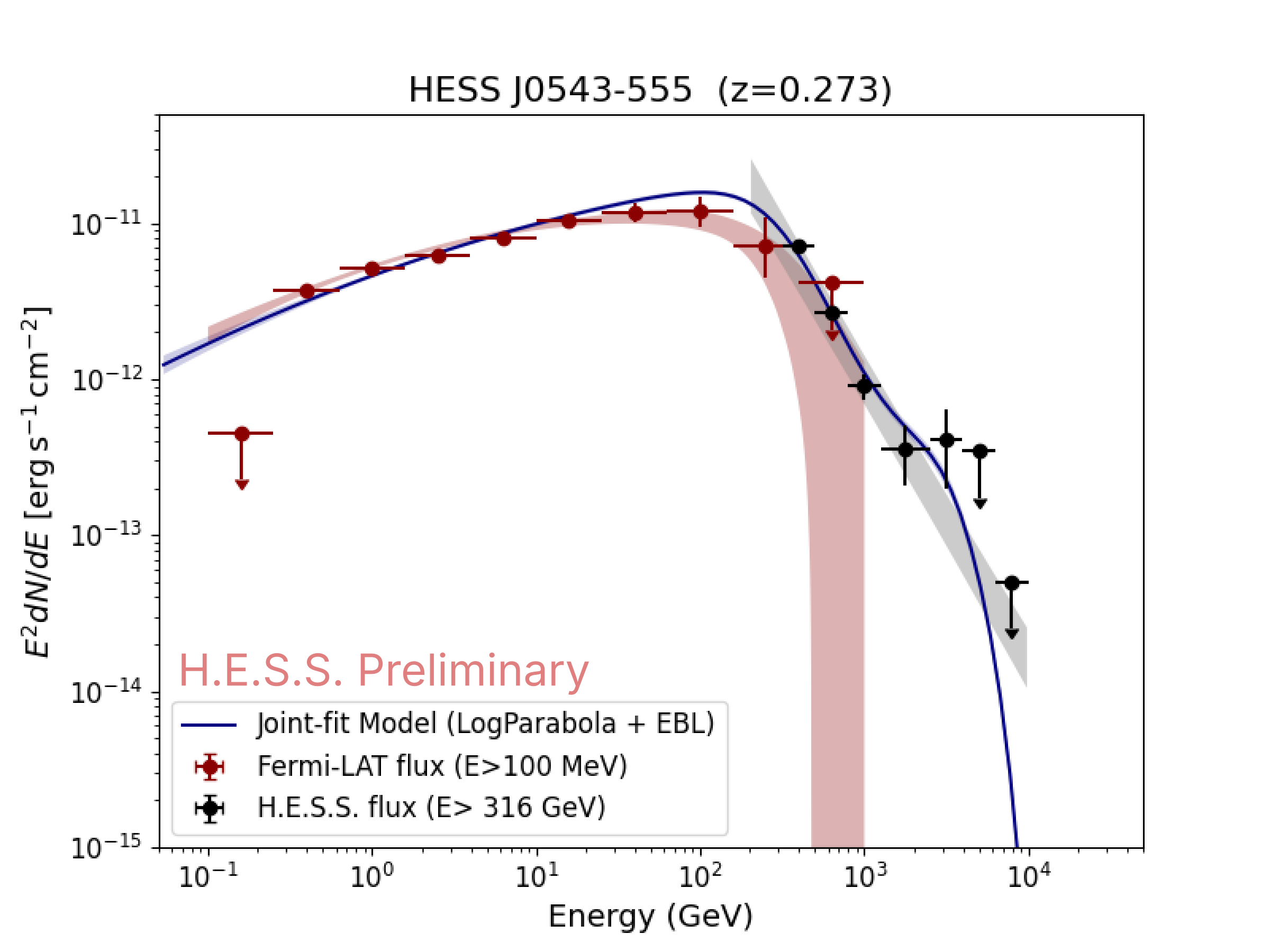}
    \includegraphics[scale=0.34]{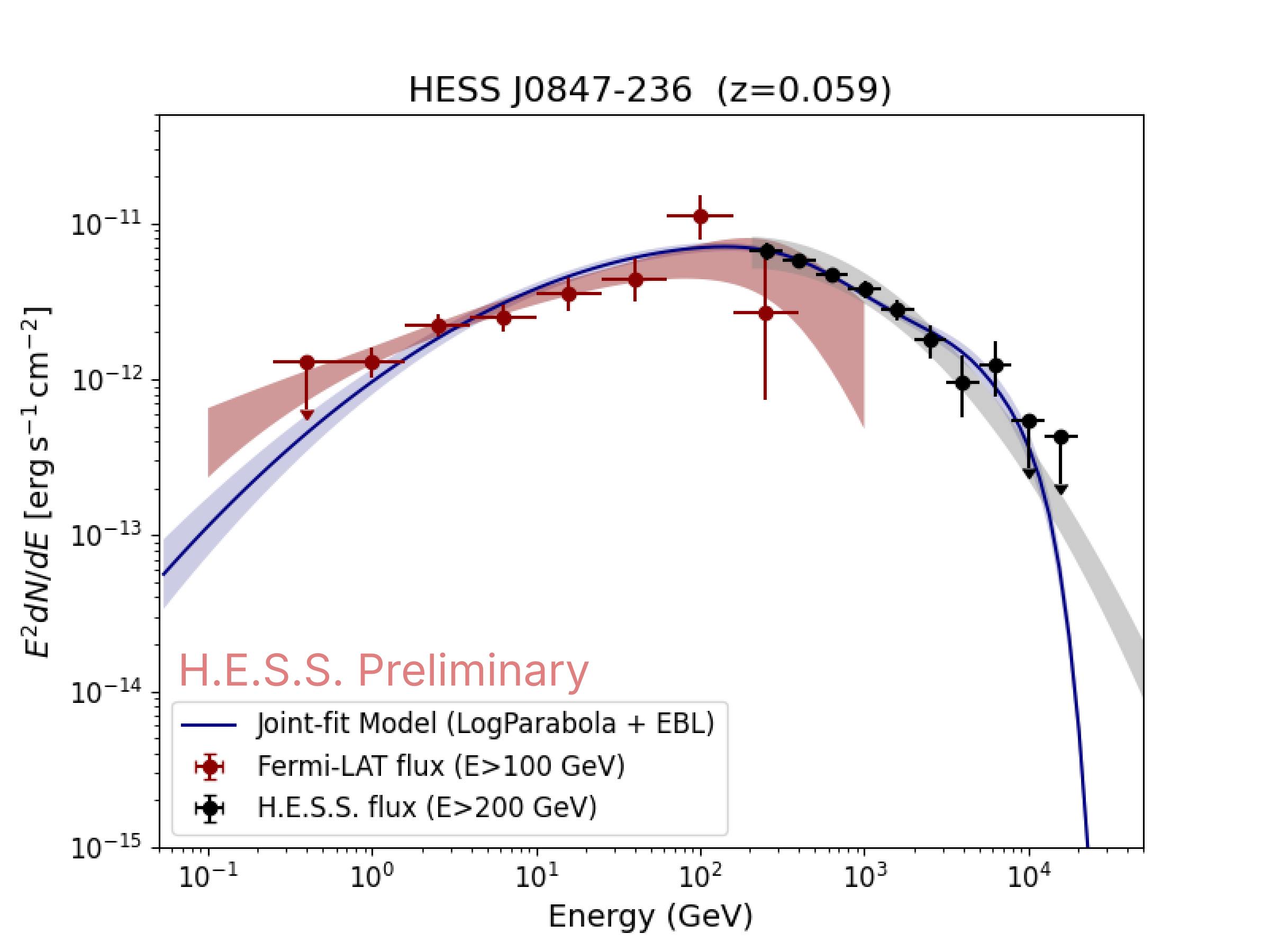}
    \includegraphics[scale=0.34]{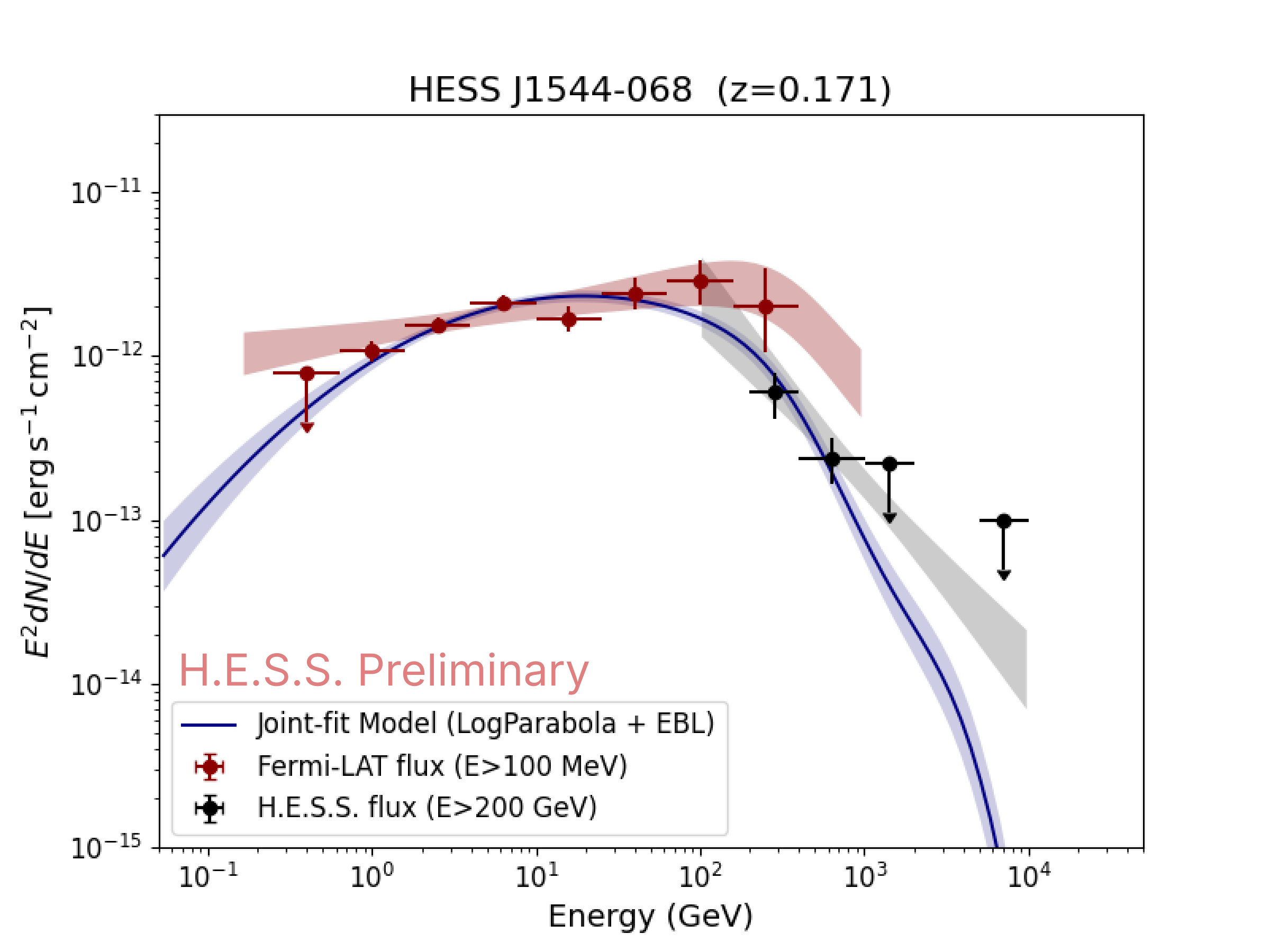}
    \includegraphics[scale=0.34]{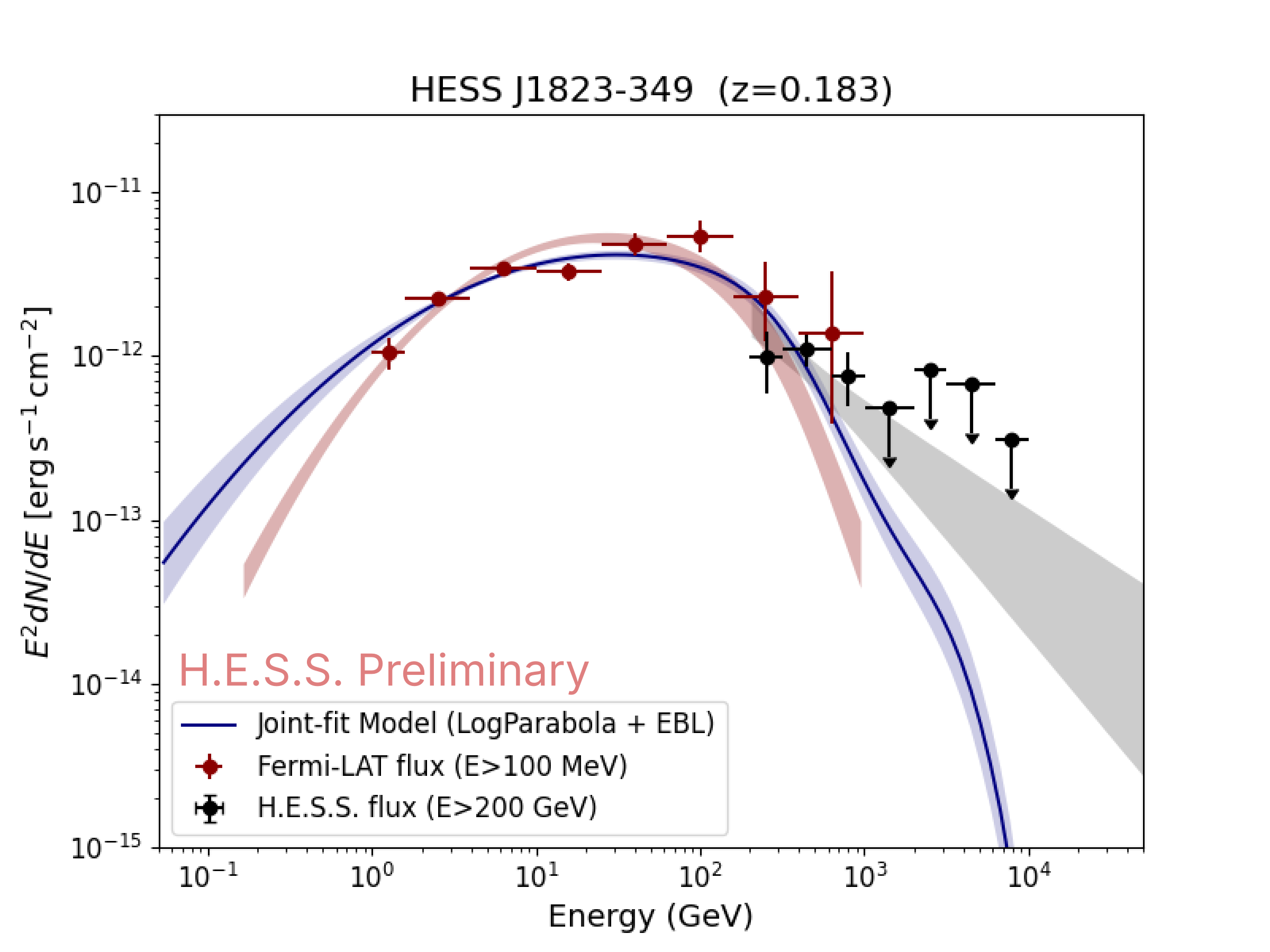}    
    \caption{Joint-fit Fermi-LAT and H.E.S.S. spectra in the energy range 100 MeV - 100 TeV.}
    \label{fig:fig4}
\end{figure*}

 
The joint \emph{Fermi}-LAT and H.E.S.S. fit from 100\,MeV to 100\,TeV (Fig.~\ref{fig:fig4} and Table~\ref{tab:table2}) uses an intrinsic LP model multiplied by the EBL attenuation \cite{Franceschini2017}, with redshift values reported in Table~\ref{tab:table1}. The LAT and H.E.S.S. data connect smoothly with a cross-calibration uncertainty ranging between 2.5--15\%  for the given flux states, which is well within the expected systematic shift between the instruments. The intrinsic spectra seem to be hard ($\alpha=1.90$--$2.25$) with mild curvature ($\beta=0.025$--$0.11$), with the high-energy SED peak between $\sim$10 and 100\,GeV. The H.E.S.S.-only fits characterise the observed spectra above 0.2 TeV, while the joint fit describes the intrinsic, EBL-corrected spectra from 100 MeV to 100 TeV, with its shape largely constrained by the LAT data below the peak, as indicated by the joint-fit spectral parameters. The location of the inverse-Compton peak, together with the hard LAT spectra, confirms the classification of these sources as high-frequency-peaked BL Lac objects (HBLs).

\begin{table*}
    \centering
    \footnotesize
    \begin{tabular}{|c|c|c|c|c|c|c|c|c|}
        \hline
        \rowcolor{lightgray}
        \textbf{H.E.S.S. name} & \textbf{Detection} & \textbf{Obs. time} & \textbf{R.A.} & \textbf{Dec.} & \textbf{Association(s)} & \textbf{4FGL} & \textbf{z} & \textbf{Type} \\
        \rowcolor{lightgray}
        \textbf{} & \textbf{($\sigma$)} & \textbf{[h]} & \textbf{(J2000)} & \textbf{(J2000)} & \textbf{} & \textbf{counterpart} & \textbf{} & \textbf{} \\
        \hline \hline
        HESS J0543-555  & 22.8 & 38.6 & 05h43m56s & -55°31$'$59$''$ & PMN J0544-5532(RBS 0679)& J0543.9-5531 & 0.273 & HBL \\
        \hline
        HESS J0847-236 & 33.1 & 14.9 & 08h47m01s & -23°36$'$52$''$ & PMN J0847-2337 & J0847.0-2336 & 0.059 & HBL \\
        \hline 
        HESS J1544-068 & 5.1 & 29.5 & 15h44m16s & -06°48$'$40.6$''$ &TGSSADR J154419.6-064914 & J1544.3-0649&0.171&HBL \\
        \hline
        HESS J1823-349 & 6.3 & 10.5 & 18h23m35s & -34°54$'$49$''$ & PMN J1823-3453 & J1823.6-3453 & 0.1826 & HBL \\
        \hline
    \end{tabular}
    \caption{H.E.S.S. Source details}
    \label{tab:table1}
\end{table*}



\begin{table*}
    \centering
    \small
    \begin{tabular}{|c|c|c|c|c|}
        \hline
        \rowcolor{lightgray}
        \textbf{Source} & \textbf{HESS Spectrum} & \textbf{E$_{thr}$} & \textbf{Flux (0.1-100 TeV)} & \textbf{Joint Spectrum (E > 100 MeV)}  \\
        \rowcolor{lightgray}
        \textbf{} & \textbf{(E > 100 GeV)} & \textbf{[TeV]} & \textbf{[$\mathrm{10}^{-12}\ \mathrm{cm}^{-2}\ \mathrm{s}^{-1}\ \mathrm{TeV}^{-1}$]} & \textbf{(EBL-corrected)}  \\
        \hline \hline
        HESS J0543-555  & $\Gamma$=3.97$\pm$0.16(stat)$\pm$0.11(sys) & 0.316 & 34.9$\pm$6.9(stat)$\pm$17.6(sys) & \makecell[l]{ $\alpha$=1.90$\pm$0.02(stat)$\pm$0.09(sys) \\ $\beta$=0.025$\pm$0.004(stat)$\pm$0.011(sys)} \\
        \hline
        HESS J0847-236 & \makecell[l]{ $\alpha$=2.67$\pm$0.07(stat)$\pm$0.02(sys) \\ $\beta$=0.20$\pm$0.07(stat)$\pm$0.03(sys)} & 0.200 & 13.4$\pm$1.1(stat)$\pm$2.0(sys) & \makecell[l]{ $\alpha$=1.95$\pm$0.025(stat)$\pm$0.05 (sys) \\ $\beta$=0.065$\pm$0.08(stat)$\pm$0.001(sys)}\\
        \hline 
        HESS J1544-068 & $\Gamma$=3.28$\pm$0.36(stat)$\pm$0.31(sys) & 0.200 & 2.03$\pm$0.47(stat)$\pm$0.74(sys) & \makecell[l]{ $\alpha$=2.24$\pm$0.07(stat)$\pm$0.08(sys) \\ $\beta$=0.08$\pm$0.02(stat)$\pm$0.01(sys)} \\
        \hline
        HESS J1823-349 & $\Gamma$=2.89$\pm$0.27(stat)$\pm$0.21(sys) & 0.200 & 3.65$\pm$0.64(stat)$\pm$1.13(sys) & \makecell[l]{ $\alpha$=2.25$\pm$0.06(stat)$\pm$0.08(sys) \\ $\beta$=0.109$\pm$0.02(stat)$\pm$0.03(sys)}  \\
        \hline
    \end{tabular}
    \caption{Spectral analysis results}
    \label{tab:table2}
\end{table*}


\subsection{Variability Searches}
\label{sec:var}
\begin{figure*}
    \centering
    \includegraphics[scale=0.32]{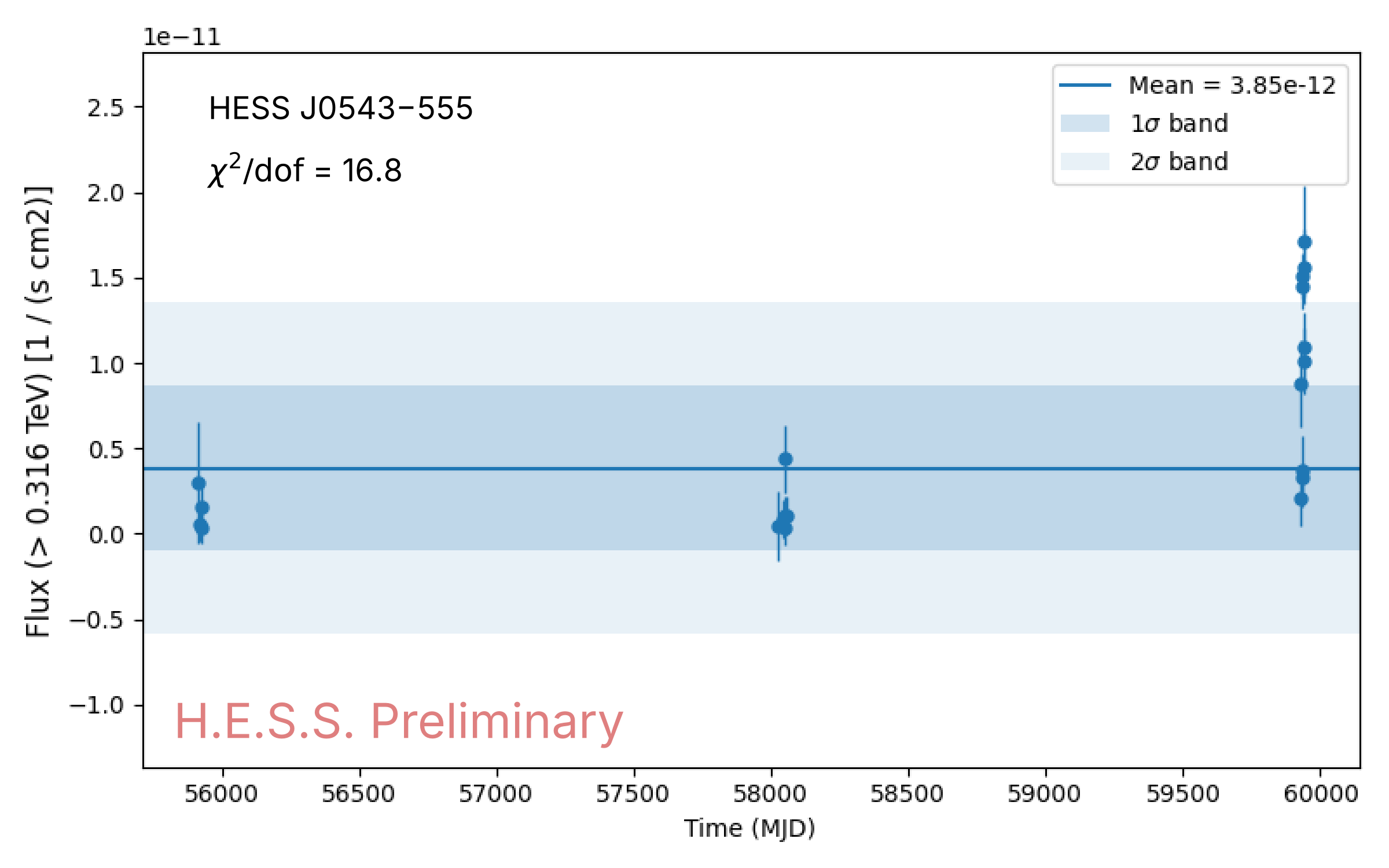}
    \includegraphics[scale=0.32]{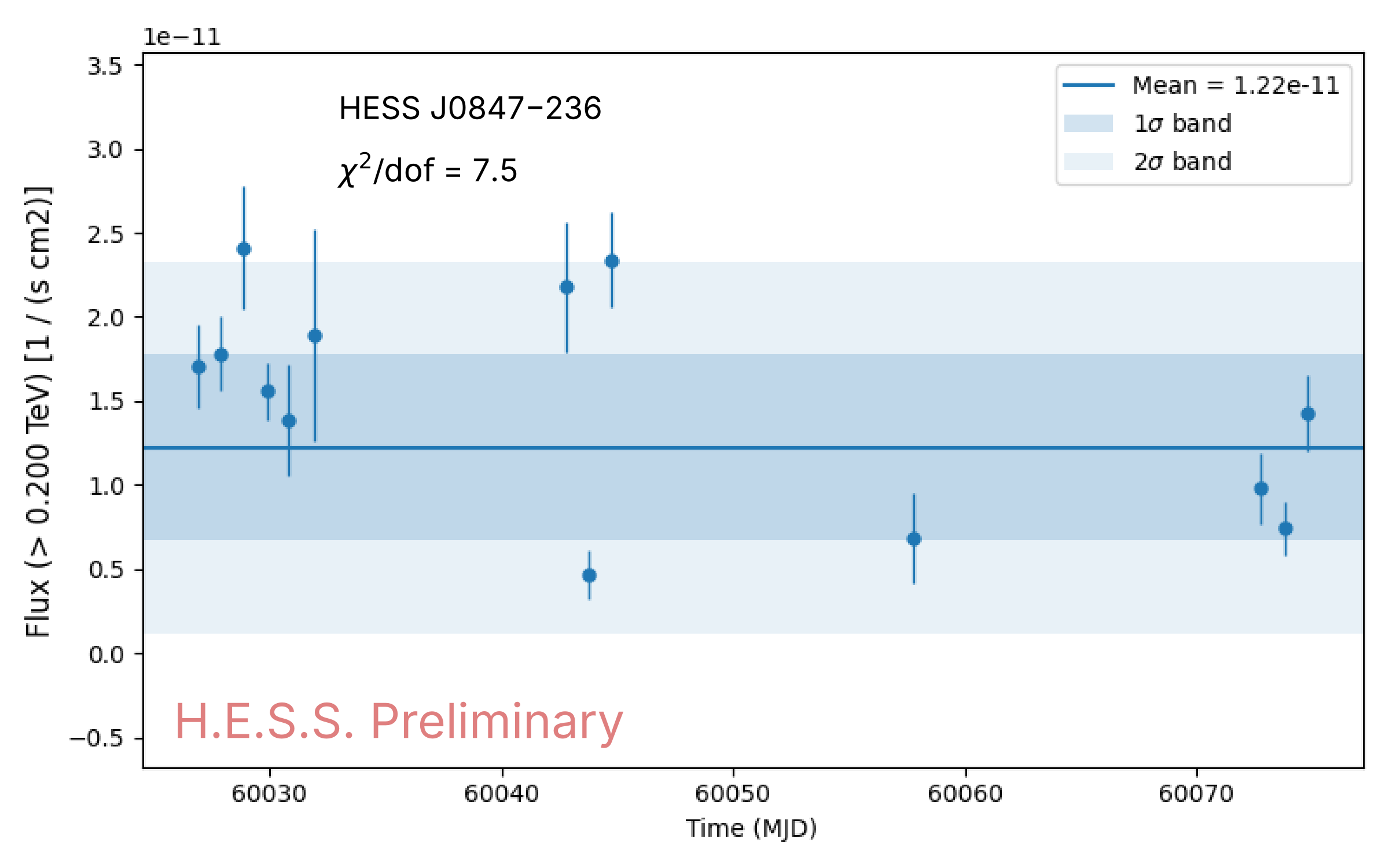}
    \includegraphics[scale=0.32]{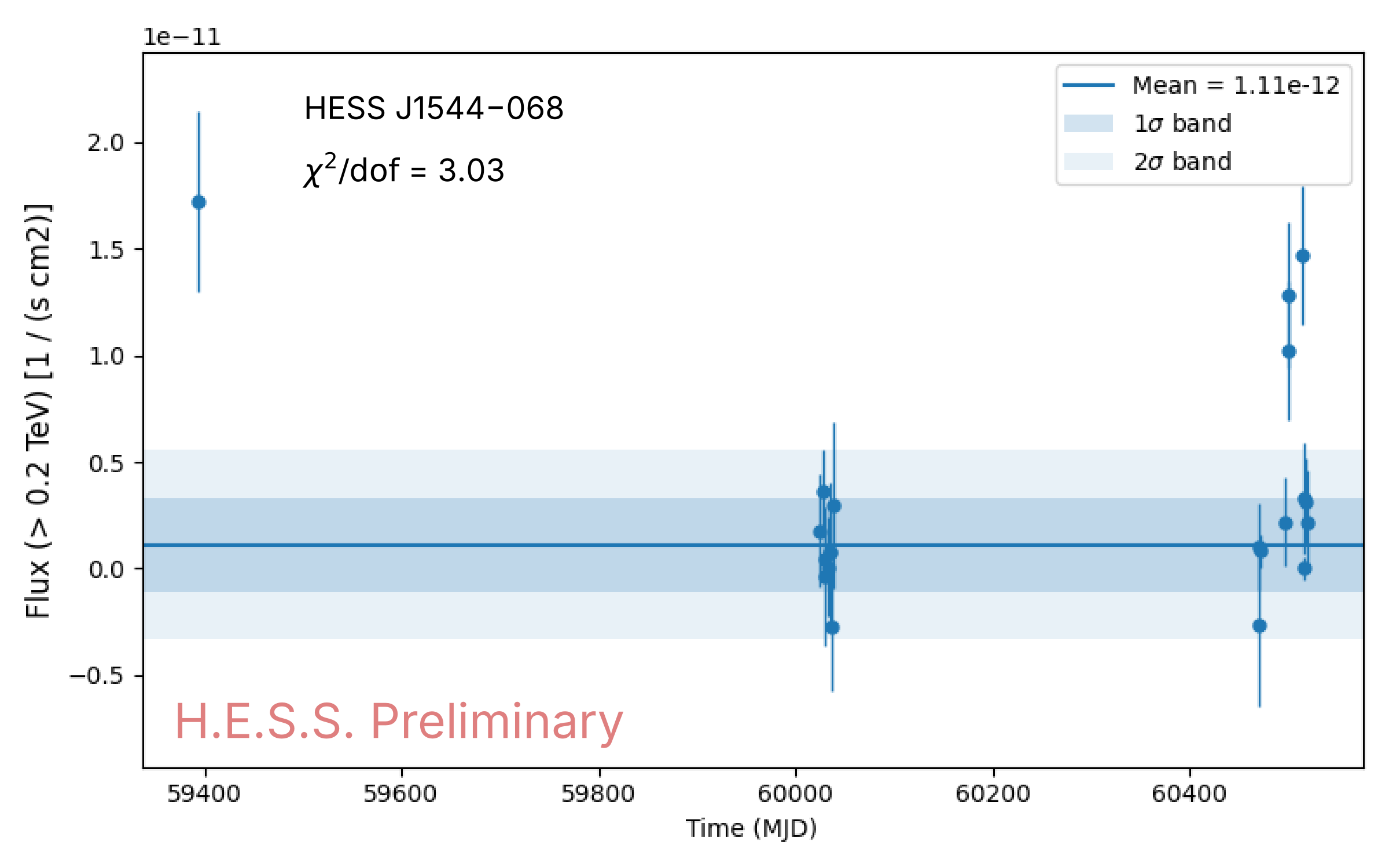}  
    \caption{H.E.S.S. nightly binned lightcurves (E$>E_{th}$) of three variable sources. The solid line shows the weighted mean flux, and the shaded regions show $\pm1\sigma$ and $\pm2\sigma$ of the intrinsic rms variability.}
    \label{fig:fig5}
\end{figure*}

We searched for VHE variability in the H.E.S.S. lightcurves (Fig.~\ref{fig:fig5}) above the energy thresholds given in Table~\ref{tab:table2}. First, as a test for overall variability, each lightcurve was fitted with a constant flux given by the weighted mean; the resulting reduced chi-square values are reported in Fig.~\ref{fig:fig5}. Additionally, we computed the fractional variability amplitude $F_\mathrm{var}$~\cite{Vaughan2003}. The shaded regions in Fig.~\ref{fig:fig5} show the $1\sigma$ and $2\sigma$ intrinsic (excess) flux variation around the weighted mean.

Three of the four sources show significant VHE variability. HESS\,J0543$-$555 ($\chi^2/\mathrm{dof}=16.8$, $F_\mathrm{var}=0.99\pm0.07$) and HESS\,J1544$-$068 ($\chi^2/\mathrm{dof}=3.03$, $F_\mathrm{var}=1.04\pm0.16$) are variable on long time scales. For HESS\,J0543$-$555, the high VHE state in December 2022 (around MJD\,$\sim$59950) coincides with the GeV high state identified with the LAT (Fig.~\ref{fig:fig1}). For HESS\,J1544$-$068, the highest flux was recorded in June 2021\,(MJD\,$\sim$59392), and again, followed by a high state in 2024. For HESS\,J0847$-$236, the flux varies on timescales from month to hours, with $\chi^2/\mathrm{dof}=90.1/12$ and $F_\mathrm{var}=0.37\pm0.06$. We also measured flux doubling and halving times of 10.4\,h and 11.0\,h  between MJD 60042.7 and 60044.7. No significant variability is detected from HESS\,J1823$-$349 for the given exposure ($\sim$10 hrs).

\section{Conclusion}
We report the discovery of VHE $\gamma$-ray emission with H.E.S.S. from four AGNs: HESS\,J0543$-$555, HESS\,J0847$-$236, HESS\,J1544$-$068 and HESS\,J1823$-$349. All four are associated with 4FGL blazars with radio and/or X-ray counterparts, and their broadband properties are consistent with the HBL class. The best-fit VHE positions, derived from a morphology analysis, coincide with the 4FGL counterparts within the H.E.S.S. PSF. Two sources are bright VHE emitters detected at more than $20\sigma$. The joint EBL-corrected fit with \emph{Fermi}-LAT reveals hard, mildly curved intrinsic spectra in the GeV--TeV range with the high-energy peak at $\sim$10--100\,GeV. Three of the four sources are variable at VHE: HESS\,J0847$-$236 on timescales of $\sim$10\,h, and HESS\,J0543$-$555 and HESS\,J1544$-$068 on long time scales.

The high detection rate among our candidates shows that long-term \emph{Fermi}-LAT data provide an efficient route to identify new VHE blazars. These detections add to the extragalactic VHE source population characterised in the H.E.S.S. Extragalactic Survey (HEGS)~\cite{HESS2025} and extend the known population of VHE-emitting blazars. An extended list of sources, including these four, will be presented in a dedicated publication. 

\vspace{0.5cm}

\textit{Acknowledgements.} The full H.E.S.S. acknowledgements can be found at \url{https://hess.in2p3.fr/acknowledgements}.

\printbibliography[title={References}]

\end{document}